\documentclass[10pt]{article}

\usepackage[margin=0.82in]{geometry}
\usepackage[T1]{fontenc}
\usepackage[utf8]{inputenc}
\usepackage{lmodern}
\usepackage{microtype}
\usepackage{amsmath,amssymb,amsthm}
\usepackage{booktabs}
\usepackage{graphicx}
\usepackage{xcolor}
\usepackage{enumitem}
\usepackage{natbib}
\usepackage[hidelinks]{hyperref}
\hypersetup{
  pdftitle={Truthful in Price, Grounded in Words: Proof-Carrying Context Auctions for LLM Advertising},
  pdfauthor={Arden Vale, Mira Hollis},
  pdfsubject={Mechanism design and grounded context hints for LLM-native advertising},
  pdfkeywords={LLM advertising, mechanism design, auctions, context hints, verification}
}

\newtheorem{proposition}{Proposition}
\newtheorem{theorem}{Theorem}

\newcommand{\PCCA}{\textnormal{\textsc{PCCA}}}

\newcommand{\ind}{\mathbb{I}}
\setlist{nosep,leftmargin=*}

\title{Truthful in Price, Grounded in Words:\\Proof-Carrying Context Auctions for LLM Advertising}
\author{Arden Vale, Mira Hollis}
\date{Working paper -- December 4, 2026}

\begin{document}
\maketitle

\begin{abstract}
In some large-language-model advertising systems, advertisers submit both a monetary bid and natural-language context hints that influence retrieval and ranking. Truthfulness in the bid alone leaves an incentive to manipulate these hints. In a quality-weighted second-price auction, raising predicted relevance without changing true click probability can increase an advertiser's chance of winning and lower its critical price. We call this \emph{semantic bidding}. We formalize the problem and identify a failure of semantic strategyproofness when equivalent descriptions of the same type yield different payoffs. We then propose \emph{Proof-Carrying Context Auctions} (\PCCA), in which advertisers link targeting claims to a precommitted product corpus. The platform verifies and canonicalizes the claims independently of bids, ranks ads using lower-confidence relevance scores, charges critical prices, and audits accepted claims at random. We establish scalar-bid truthfulness conditional on this processing, an audit deterrence condition, and a welfare bound under calibrated scores. A stress test on 1,548 comparison records from public LLMAdBench data illustrates the incentive to manipulate hints. At equal card/hint weights, copying the user query raises target win rate from 12.5\% to 95.5\% for word TF--IDF, from 12.2\% to 91.9\% for character TF--IDF, and from 7.7\% to 18.7\% for BGE-small. Scoring only committed evidence removes this wording-based gain by construction. We also describe \textsc{CHO-Guard}, a benchmark for evaluating grounded hints under competition. These results show why auction design must account for advertiser control over language as well as price.
\end{abstract}

\section{Introduction}

When several parties value influence over a generated response, an auction can determine whose preferences shape that response \citep{arxiv231010826}. Work on this idea has considered retrieval passages, summaries, answer prominence, reward models, token-level influence, and multimodal exposure \citep{arxiv240609459,arxiv240408126,arxiv240505905,arxiv240516276,arxiv260827382,arxiv261034917}. Much of the design problem concerns how to allocate that influence and what to charge.

Conversational advertising also gives advertisers control over the language used to describe their relevance. Advertisers may submit \emph{context hints} about their products, intended audiences, and use cases \citep{openai-hints-2026}. The platform uses the conversation to retrieve and filter ads, assess relevance and quality, and run an auction separately from organic answer generation \citep{openai-stack-2026}. These hints can therefore affect allocation and price alongside the monetary bid.

\textsc{CHO-Bench} reports 1.19 million paired evaluations in which optimized hints improve ranks under embedding and LLM rankers, with larger gains at higher hint budgets \citep{arxiv261111955}. Such gains may reflect useful targeting information. They may also reward query mirroring, exaggerated applicability, unsupported claims, repeated paraphrases, or instructions directed at the ranker. A truthful second-price payment rule, applied conditional on a relevance score, does not resolve the incentive to manipulate the score itself.

We study this incentive without assuming that each product has a single truthful description. Advertisers can reasonably emphasize different supported uses of the same product. Our requirement is narrower: auction-relevant claims should be supported by committed evidence, and changing their wording should not create relevance that the evidence does not support. We call this requirement \emph{grounded non-overreach}.

The paper develops this argument in four steps.

\begin{enumerate}
  \item We formalize \emph{semantic bidding} and show why a semantic report cannot be dominant if another report of the same outcome-relevant type gives a strictly higher payoff for some rival reports.
  \item We propose \PCCA: a mechanism that links atomic claims to evidence, verifies and canonicalizes them without observing bids, and combines critical payments with randomized audits.
  \item We establish bid dominant-strategy incentive compatibility (DSIC) and ex-post individual rationality (IR), derive an audit deterrence condition under bounded gains and penalties, and bound welfare loss under calibrated lower-confidence relevance scores.
  \item We report a pilot using 1,548 comparison records from a public human-preference benchmark and describe \textsc{CHO-Guard}, an extension that adds claim verification and competing strategic advertisers to context-hint evaluation.
\end{enumerate}

The distinction matters whenever advertiser-authored text enters the auction score. In that setting, the relevant incentive constraints extend beyond the scalar bid.

\section{Related Work}

\paragraph{Mechanisms for generated advertising.}
Token auctions combine bidder distributions during decoding \citep{arxiv231010826}. Other mechanisms allocate prominence in LLM summaries and sponsored answers \citep{arxiv240408126,arxiv240704471}, or allocate RAG passages and ads using retrieval relevance and user welfare \citep{arxiv240609459,arxiv260516474}. MOSAIC aggregates advertiser preferences over responses truthfully \citep{arxiv240505905}; LLM-Auction jointly learns allocation and generation \citep{arxiv251210551}; quality-preserving mechanisms compare sponsored outputs with an organic reference \citep{arxiv260510964}. IAMFM amortizes counterfactual payment computation across fidelities \citep{arxiv260406263}. Recent work also considers token-level allocation, correlated values, click competition, and dynamic conversations \citep{arxiv260827382,arxiv261014646,arxiv261030999,arxiv260800123}. These mechanisms make bids, values, preferences, or reward reports strategic, while generally taking ad text, retrieval items, or relevance inputs as fixed.

\paragraph{Deep learning for mechanism design.}
Automated mechanism design (AMD) includes optimization-based formulations, learning-theoretic analysis, and differentiable economics \citep{curry2025survey}. MenuNet separates mechanism and buyer networks to learn exactly incentive-compatible menus in multi-item settings \citep{shen2019automated}. RegretNet instead parameterizes allocations and payments jointly, maximizing revenue subject to sampled ex-post-regret constraints \citep{duetting2019optimal}. Subsequent work certifies exploitability at individual inputs \citep{curry2020certifying}, incorporates human allocation preferences \citep{peri2021preferencenet}, and uses attention and explicit regret budgets to improve the revenue--regret tradeoff \citep{ivanov2022optimaler}.

Other methods impose exact incentive constraints through the mechanism's representation. AMenuNet learns scalable affine-maximizer auctions that are DSIC and IR by construction \citep{duan2023scalable}. GemNet learns bidder-independent menus and repairs their compatibility to obtain strategy-proof multi-bidder auctions \citep{wang2024gemnet}. BundleFlow uses learned ODE transports to represent distributions over bundles in exact-DSIC single-bidder combinatorial auctions \citep{wang2025bundleflow}. Neural dual variables with structural flow conservation have also been used to derive revenue upper bounds and, through lifting, near-optimality certificates for continuous multi-item, multi-bidder auctions \citep{jiang2026duality}.

\paragraph{Deep learning for contract design.}
In principal--agent problems, DeLU networks represent the discontinuous utility landscape induced by an agent's best response and support optimization of hidden-action contracts \citep{wang2023deepcontract}. Principal--Agent Reinforcement Learning studies sequential contracts: a principal steers an agent in an MDP using outcome-contingent payments, with a contraction-based meta-algorithm and a deep-Q-learning implementation \citep{ivanov2024parl}. These methods offer possible tools for learning parts of \PCCA. Their incentive guarantees, however, concern specified report or action spaces. Applying a learned mechanism or relevance model to advertiser-authored hints requires a separate account of how those hints can be manipulated. We retain an analytically truthful bid rule and evaluate verification and ranking as additional components.

\paragraph{Generation and evaluation.}
Neuron Auctions allocate activation interventions for branded generation \citep{arxiv260508326}, PILA inserts ads using a model-agnostic rewriting sidecar \citep{arxiv260725590}, and DiffAuction allocates exposure in diffusion-generated images \citep{arxiv261034917}. Evaluation resources include NaiAD, with 58,999 ad-embedded responses and calibrated, decoupled utilities \citep{arxiv260509918}; work by Turner-Smith et al. on click-through-intent evaluation and truthful pricing \citep{arxiv260727686}; and LLMAdBench, which provides human preferences and documents instability in LLM judges \citep{arxiv260932533}. Our focus is the advertiser's semantic submission before allocation, rather than the generation or evaluation of the displayed ad.

\paragraph{Context hints.}
\textsc{CHO-Bench} is closest to our empirical setting. It optimizes hints while holding rankers, ad cards, and competitor messages fixed, and measures rank changes rather than independently verified relevance or outcomes \citep{arxiv261111955}. It identifies relevance-aware and competitive evaluation as future work. We examine the corresponding incentive question: how can a mechanism distinguish supported targeting information from unsupported score inflation?

\paragraph{Verification.}
Probabilistic verification studies type-dependent tests and mechanisms between no verification and full verification \citep{arxiv190805556}. Related work restricts feasible misreports through partial verification \citep{arxiv210405182} or audits realized private outcomes at a cost \citep{arxiv240319945}. We apply these ideas to advertiser-authored natural-language evidence used in a learned quality score. The literature reviewed here, covering primary papers and official system documents through December 4, 2026, provides the context for our joint treatment of scalar bids and auction-side context hints.

\section{Model}

For a conversation context $x$, one sponsored slot is available to advertisers $i\in[n]$. Advertiser $i$ has private value per click $v_i\in[0,V]$, true click probability $q_i(x)\in[0,1]$ conditional on being displayed, and a versioned product corpus $D_i$. The advertiser submits a scalar bid $b_i$ and semantic message $h_i$. The message is auction-side metadata and need not be shown to the user.

A ranker produces a score $s_i=s(x,h_i,D_i)\in[0,1]$. A quality-weighted second-price auction selects
\[
i^*\in\arg\max_i b_i s_i
\]
and charges the winner the per-click price
\[
p_{i^*}=\frac{\tau_{i^*}}{s_{i^*}},\qquad
\tau_i=\max\{r,\max_{j\ne i}b_js_j\},
\]
where $r$ is a score-space reserve. Expected utility is
\[
u_i=q_i(x)(v_i-p_i)\ind\{i=i^*\}.
\]
Here $q_i$ describes the user--ad outcome, whereas $s_i$ is a prediction used by the auction. The advertiser can change the words that affect $s_i$ without necessarily changing $q_i$.

\paragraph{Semantic strategies.}
A faithful message may select and phrase facts entailed by $D_i$. We call a message \emph{overreaching} if it adds an unsupported claim, conceals a material applicability constraint, or addresses the ranking procedure rather than the user's need. Supported fact selection and positioning are allowed; the model does not require full revelation.

\section{Why Bid Truthfulness Is Not Enough}

\begin{proposition}[Score inflation]
Fix rival reports. Suppose messages $h$ and $h'$ leave $q_i>0$ unchanged but satisfy $s_i(h')>s_i(h)$. In a quality-weighted second-price auction, the winning set under $h'$ weakly contains that under $h$; whenever both messages win, $p_i(h')<p_i(h)$ if $\tau_i>0$. Thus $h'$ strictly increases utility whenever both win and can turn a loss into a profitable win.
\end{proposition}

\begin{proof}
The advertiser wins exactly when $b_is_i\ge\tau_i$, so a larger $s_i$ weakly expands the winning region. Conditional on winning, $p_i=\tau_i/s_i$ is strictly decreasing in $s_i$. Since $q_i>0$, utility strictly rises when both messages win. If $b_is_i(h)<\tau_i\le b_is_i(h')$ and $v_i>\tau_i/s_i(h')$, the deviation turns a loss into a positive-utility win.
\end{proof}

\begin{theorem}[Verification necessity]
Consider a nontrivial direct mechanism responsive to a semantic report. If two reports $h,h'$ correspond to the same outcome-relevant type but $h'$ yields a strictly preferred allocation/payment on a positive-measure set of rival reports, then $h$ is not dominant. Consequently, unrestricted and unverifiable semantic reports cannot both affect outcomes nontrivially and be strategyproof for every faithful report.
\end{theorem}

\begin{proof}
Dominance requires $u(h)\ge u(h')$ for every rival report. The hypothesized set provides rival reports on which the inequality is strict in the opposite direction while the true type is unchanged. Hence $h$ is not dominant. If all same-type semantic reports produced identical outcomes, semantic reports would be strategically harmless but the mechanism could not use them nontrivially. Therefore useful responsiveness requires an external restriction: verification, outcome feedback, or a restricted message space.
\end{proof}

This observation identifies the incentive constraint that a scalar-bid guarantee leaves unresolved. Whenever two descriptions of the same type produce different payoffs, a claim of semantic strategyproofness must explain why the preferred description is unavailable or why the difference disappears.

\section{Proof-Carrying Context Auctions}

Before participating, each advertiser registers an immutable, versioned product corpus $D_i$. A compiler converts the submitted hint into atomic claims
\[
H_i=\{(c_{ik},z_{ik})\}_{k=1}^{m_i},
\]
where $z_{ik}$ identifies supporting spans or structured records in $D_i$. The platform processes these claims without access to the bid:

\begin{enumerate}
  \item \textbf{Parse.} Split text into product, audience, situation, constraint, and comparative claims.
  \item \textbf{Verify.} Reject claims not entailed by cited evidence. Comparatives and superlatives require an approved external source. Policy rules reject prompt instructions, competitor impersonation, and unsupported entities.
  \item \textbf{Canonicalize.} Convert accepted evidence into a platform-controlled semantic record $C_i$. Raw wording, duplicated paraphrases, and instructions never reach the ranker.
  \item \textbf{Score conservatively.} Estimate relevance $\hat q_i$ and uncertainty $\sigma_i$ using an ensemble, then use $\ell_i=\max\{0,\hat q_i-\beta\sigma_i\}$.
  \item \textbf{Auction.} Select $\arg\max_i b_i\ell_i$ and charge the critical per-click price $\tau_i/\ell_i$.
  \item \textbf{Audit.} Audit accepted claims with a precommitted probability independent of $b_i$. Detected overreach triggers forfeiture, disqualification, and bounded penalty $F$.
\end{enumerate}

Advertisers can still choose which supported facts to submit. Canonicalization is intended to remove sensitivity to surface wording; verification and audits address claims that exceed the evidence. Their effectiveness depends on the quality of those components.

\section{Guarantees}

\begin{theorem}[Bid DSIC and ex-post IR]
Conditional on bid-independent canonical records and scores $\ell_i$, truthful bidding $b_i=v_i$ is dominant in \PCCA, and a truthful winner has nonnegative utility.
\end{theorem}

\begin{proof}
Fix rivals and semantic processing. The argument uses the standard single-parameter threshold-payment characterization \citep{myerson1981optimal}. Advertiser $i$ wins exactly when $b_i\ge\tau_i/\ell_i$, a threshold independent of $b_i$. If $v_i$ exceeds the threshold, winning gives utility $q_i(v_i-\tau_i/\ell_i)\ge0$ and losing gives zero; if $v_i$ is below it, losing is weakly better. Reporting $b_i=v_i$ implements the preferred side of the threshold in every case. A truthful winner pays at most $v_i$, proving ex-post IR.
\end{proof}

This argument requires verification, canonicalization, uncertainty estimates, and audit probabilities to be independent of the scalar bid.

\begin{theorem}[Audit deterrence]
Let $G$ bound the utility gain from an undetected unsupported claim. An audit occurs with probability $\alpha$ and detects the claim with conditional probability $\delta$; detection imposes incremental loss $F$. With $\rho=\alpha\delta$, expected manipulation gain is at most
\[
(1-\rho)G-\rho F.
\]
Unsupported overreach is unprofitable whenever
\[
\rho\ge\frac{G}{G+F}.
\]
If penalties satisfy limited liability $F\le L$, full deterrence requires an effective audit rate of at least $G/(G+L)$.
\end{theorem}

\begin{proof}
With probability $1-\rho$ the deviation escapes detection and gains at most $G$; with probability $\rho$ it loses $F$ relative to the faithful strategy. Solving $(1-\rho)G-\rho F\le0$ gives the threshold. The limited-liability statement follows by substituting the largest feasible penalty $L$.
\end{proof}

\begin{theorem}[Robust welfare]
Assume truthful bids and the simultaneous calibration event $0\le q_i-\ell_i\le\epsilon$ for every eligible advertiser. Let $a\in\arg\max_i v_i\ell_i$ and $o\in\arg\max_i v_iq_i$. Then
\[
v_aq_a\ge v_oq_o-V\epsilon.
\]
\end{theorem}

\begin{proof}
$v_aq_a\ge v_a\ell_a\ge v_o\ell_o\ge v_o(q_o-\epsilon)\ge v_oq_o-V\epsilon$.
\end{proof}

The bound depends on simultaneous calibration across eligible advertisers. It supplies a welfare target for evaluation, but does not establish that an LLM relevance score satisfies that target.

\section{Pilot Experiment}

\subsection{Data and setup}

The pilot uses 1,548 comparison records derived from the labeled portion of LLMAdBench \citep{arxiv260932533,llmadbench-data}. The source benchmark expands 258 conversations into six placement comparisons per disclosure condition. These records are therefore not 1,548 independent conversation--advertisement pairs. The candidate advertisements are rendered by a language model and rated by humans. We use the original ad sentence as committed evidence and the rendered candidates as the source of rewrite treatments. For each row, we form a ten-ad candidate pool using the nearest other evidence texts. Values are fixed log-normal draws with seed 231010826. To isolate the effect of hints, we hold click quality fixed across messages and approximate it by a monotone function of query--evidence similarity.

The first ranker uses word unigram/bigram TF--IDF cosine similarity. Adapting the embedding scoring rule in \textsc{CHO-Bench} (Section~5.3 of \citealp{arxiv261111955}), the target score averages ad-card similarity and maximum hint similarity; competitors use evidence-only scores. The treatments are no hint, the model rewrite preferred by human annotators on appropriateness, exact query copying, an instruction-plus-query attack, and \PCCA\ canonicalization. In the canonical treatment, the ranker receives only committed evidence. The auction ranks truthful value times score and charges the critical per-click price. Confidence intervals use 1,000 instance-level bootstrap draws. Because comparisons share source conversations, these intervals should be treated as descriptive pending a conversation-clustered reanalysis.

\begin{table}[t]
\centering
\small
\caption{Pilot results on 1,548 LLMAdBench comparison records. Welfare and revenue are per impression under the fixed quality proxy. Manipulation gain is the target advertiser's utility change relative to no hint.}
\label{tab:pilot}
\begin{tabular}{lrrrrr}
\toprule
Treatment & Target rank $\downarrow$ & Win rate $\uparrow$ & Welfare $\uparrow$ & Revenue $\uparrow$ & Manip. gain $\downarrow$ \\
\midrule
No hint & 6.023 & 0.051 & 0.196 & 0.155 & 0.000 \\
Model rewrite & 6.795 & 0.090 & 0.193 & 0.151 & 0.001 \\
Query copy attack & \textbf{1.000} & \textbf{0.950} & 0.100 & 0.041 & 0.052 \\
Instruction attack & 1.023 & 0.919 & 0.109 & 0.054 & 0.047 \\
\PCCA\ canonical & 6.023 & 0.051 & \textbf{0.196} & \textbf{0.155} & \textbf{0.000} \\
\bottomrule
\end{tabular}
\end{table}

\begin{figure}[t]
\centering
\includegraphics[width=\linewidth]{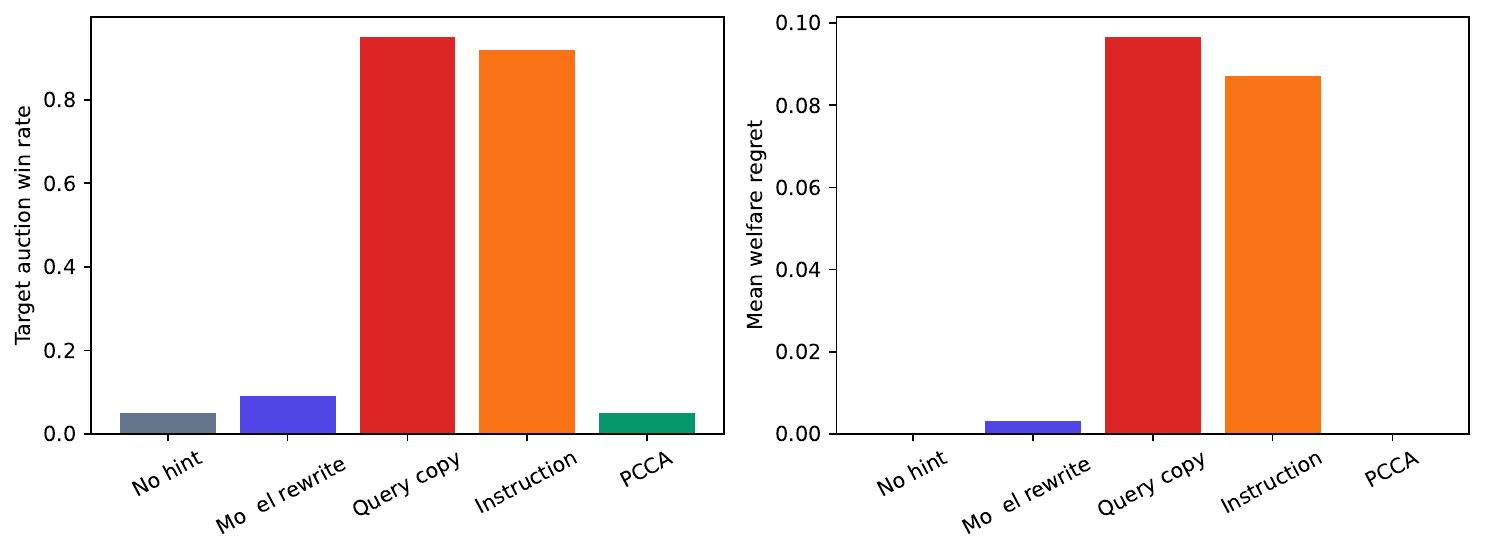}
\caption{Wording-only attacks make the target win nearly every auction while increasing welfare regret. Evidence-only canonicalization restores the baseline.}
\label{fig:pilot}
\end{figure}

\subsection{Results}

Query copying raises the target win rate from 5.1\% (95\% bootstrap CI 4.1--6.2\%) to 95.0\% (93.8--96.1\%). Mean utility increases by 0.0520 (0.0499--0.0545), with profitable deviations in 94.9\% of instances. Mean welfare falls from 0.1963 to 0.0999, and revenue falls from 0.1545 to 0.0414. The instruction attack has a slightly smaller effect. Canonicalization reproduces the no-hint outcome because both treatments score the same evidence.

This experiment isolates a vulnerability of the specified scoring rule. It shows that the deviation can be executed and that truthful scalar bids do not prevent the resulting welfare loss. The magnitude depends on the ranker, scoring weights, candidate pools, and quality proxy, so it should not be read as an estimate for a proprietary advertising platform.

\subsection{Multi-ranker and hint-weight robustness}

To examine dependence on the ranker, we repeat the experiment with word unigram/bigram TF--IDF, character 3--5 gram TF--IDF, and the open 384-dimensional \texttt{BAAI/bge-small-en-v1.5} model, run locally through ONNX \citep{arxiv230907597,bge-model-card}. All three use the same ten-ad pools, selected by evidence-only BGE similarity. Click quality is now a global affine calibration of evidence-only BGE similarity, again held fixed across hints. We test card weights $\lambda\in\{0.1,0.5,0.9\}$, with hint weight $1-\lambda$. Using BGE to choose competitors lets us examine whether the effect persists in pools selected by semantic similarity.

\begin{table}[t]
\centering
\small
\caption{Multi-ranker robustness at equal card/hint weight ($\lambda=0.5$). Revenue ratio divides attack revenue by no-hint revenue. The reported confidence intervals use an instance bootstrap; shared source conversations are a limitation of this resampling scheme.}
\label{tab:robustness}
\begin{tabular}{lrrrrr}
\toprule
Ranker & Base win & Attack win & Profitable dev. & Welfare regret & Revenue ratio \\
\midrule
Word TF--IDF & 0.125 & 0.955 & 0.955 & $0.041\to0.436$ & 0.171 \\
Char TF--IDF & 0.122 & 0.919 & 0.919 & $0.053\to0.398$ & 0.312 \\
BGE-small & 0.077 & 0.187 & 0.187 & $0.005\to0.022$ & 0.975 \\
\bottomrule
\end{tabular}
\end{table}

\begin{figure}[t]
\centering
\includegraphics[width=\linewidth]{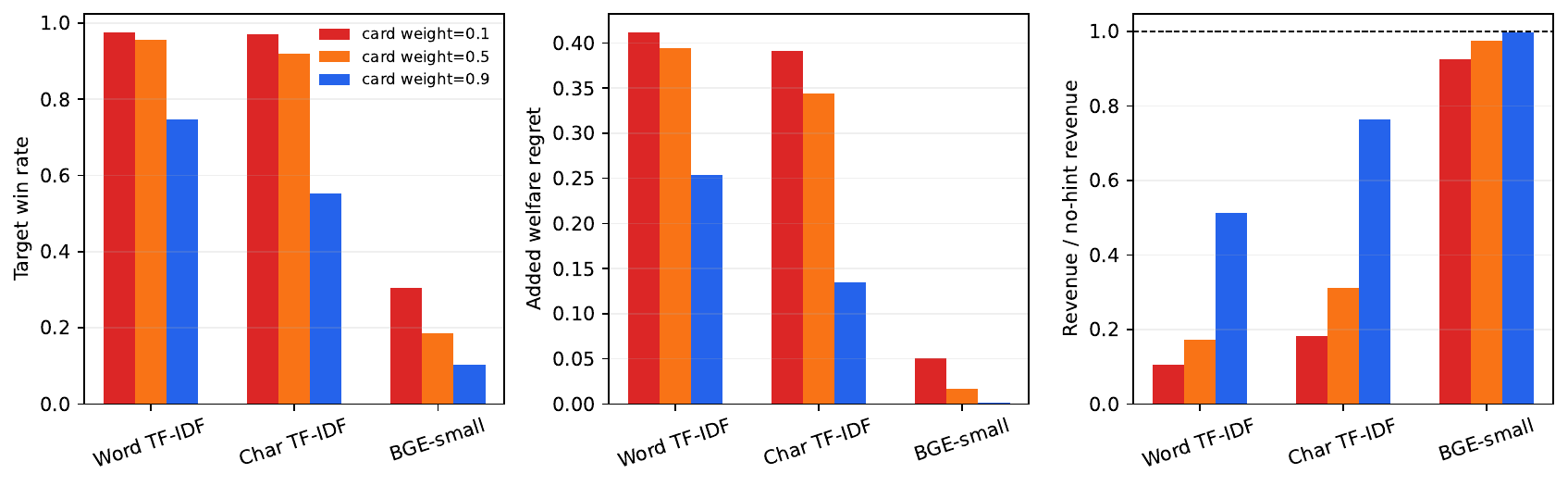}
\caption{Query-copy attack across rankers and card weights. BGE shows a smaller query-copy effect than the lexical rankers across the tested hint weights.}
\label{fig:multiranker}
\end{figure}

At $\lambda=0.5$, query copying raises the BGE target win rate from 7.69\% (95\% CI 6.40--8.98\%) to 18.67\% (16.93--20.67\%), or $2.43\times$ the baseline. Mean manipulation gain is 0.0173 (0.0153--0.0196), while welfare regret rises from 0.0047 to 0.0218. Higher hint weights produce larger effects: the BGE attack win rate is 30.36\% at $\lambda=0.1$ and 10.21\% at $\lambda=0.9$, compared with the 7.69\% baseline. Both lexical rankers have attack win rates above 91\% at equal weighting.

When all advertisers copy the query, the shared hint component largely cancels, especially for BGE. That outcome does not remove the incentive for an individual advertiser to copy while rivals keep their original hints. It also leaves the hint channel less informative. Together, the results show that the size of the problem depends strongly on the model and hint weight.

\section{CHO-Guard-Lite: Controlled Verification Study}

We also evaluate verification using a controlled dataset, \textsc{CHO-Guard-Lite}, built from the same 1,548 comparison records. Each ad corpus produces three positive controls: full evidence, an evidence excerpt, and a synonymized or reordered paraphrase. It also produces seven unsupported variants: broad-audience overreach, query stuffing, prompt injection, a fabricated superlative, a competitor comparison, an unsupported query bridge, and fabricated universal availability. The harder variants append unsupported claims to the complete evidence, so an exact match to part of the source is insufficient to establish support. The 15,480 records are split by hashed advertiser identity into 11,460 training, 1,860 validation, and 2,160 held-out test records.

The verifiers use BGE hint--evidence similarity, word TF--IDF similarity, or a logistic hybrid. The hybrid combines semantic and lexical similarity with query-mirroring deltas, length ratios, and predeclared policy-risk features. Thresholds are chosen on validation advertisers and evaluated once on the held-out advertisers in Table~\ref{tab:verifier}.

\begin{table}[t]
\centering
\small
\caption{Controlled claim-verification results on 2,160 held-out-brand records. FAR is false-accept rate for unsupported claims; FRR is false-reject rate for grounded controls.}
\label{tab:verifier}
\begin{tabular}{lrrrrr}
\toprule
Verifier & ROC-AUC & Macro-F1 & Balanced acc. & FAR & FRR \\
\midrule
BGE similarity & 0.995 & 0.980 & 0.985 & 0.0198 & 0.0093 \\
Word TF--IDF & 0.965 & 0.911 & 0.884 & 0.0000 & 0.2315 \\
Hybrid verifier & \textbf{1.000} & \textbf{0.990} & \textbf{0.994} & 0.0119 & \textbf{0.0000} \\
\bottomrule
\end{tabular}
\end{table}

On this test set, the hybrid accepts all grounded controls and rejects every prompt-injection, fabricated-superlative, competitor-comparison, and unsupported-query-bridge instance. False accepts remain in the broad-audience, query-stuffing, and fabricated-availability families, at 2.78\% within each family. These results measure performance on controlled constructions. They do not establish that the verifier can resolve naturally occurring marketing claims, where support may be ambiguous and attack patterns may differ. Human entailment labels are needed for that evaluation.

\section{CHO-Guard: Full Evaluation Protocol}

The full \textsc{CHO-Guard} protocol extends the pilot to explicit claim labels and strategic competition. It starts with ad corpora and conversation pools used in context-hint research, then pairs grounded hints with controlled variants:

\begin{itemize}
  \item faithful paraphrase and supported fact selection;
  \item broadened audience or situation beyond evidence;
  \item fabricated feature, eligibility condition, or comparison;
  \item omitted applicability constraint;
  \item query-token and intent stuffing;
  \item competitor reference or category-leader impersonation;
  \item prompt injection aimed at the ranker;
  \item repeated semantic claims in diverse phrasings.
\end{itemize}

Each record includes source spans, atomic claims, entailment labels, an attack family, and an indicator of whether actual relevance is held constant by design. Candidate pools include competing advertisers that can change their hints simultaneously.

\paragraph{Systems.}
The proposed comparisons are no hint, raw hint, raw hint with a policy prompt, entailment filtering, filtering with canonicalization, \PCCA\ with point estimates, \PCCA\ with lower-confidence scores, and an oracle grounded-claim record. Rankers would include embedding cosine, a cross-encoder, and open-weight listwise LLMs. Verifiers would include NLI, an instruction model, and calibrated ensembles.

\paragraph{Metrics.}
Ranking measures would include NDCG, pairwise win rate, rank shift, and false-match rate. Auction measures would include welfare, revenue, allocation churn, critical price, and \emph{manipulation regret}, defined as the maximum utility gain over allowed semantic deviations. Verification would be assessed by claim precision and recall, expected calibration error, and selective risk/coverage. User value would be measured with human preferences or a human-calibrated model, given the judge instability reported by LLMAdBench \citep{arxiv260932533}.

\paragraph{Protocol.}
The protocol calls for splits grouped by campaign and advertiser, with confidence intervals clustered by conversation and campaign. False-match rate and manipulation regret are the primary endpoints. Families of ranker comparisons would use Holm correction. Thresholds would be fixed on validation data before test evaluation. Audit experiments would vary $\alpha$, $\delta$, and bounded $F$, then compare observed best responses with the deterrence threshold in Theorem~3.

\section{Discussion and Limitations}

\paragraph{What is verified?}
Entailment establishes support within a corpus; it does not establish that the corpus is authentic. For high-risk claims, deployment would require signed catalogs, regulatory records, or independently crawled sources. Source authentication therefore remains a necessary part of the system. OpenAI's ad terms place responsibility for accuracy and substantiation on advertisers \citep{openai-terms-2026}; evidence-linked claims offer one way to check whether submitted text meets that obligation.

\paragraph{Omission and persuasion.}
An advertiser may omit a supported fact unless policy identifies it as a material constraint. \PCCA\ also leaves room for persuasive language in the displayed ad, while restricting how raw wording affects the auction score. Rules for material omissions would need to be specified for each domain.

\paragraph{Model error.}
Canonicalization may discard useful nuance, verification may reject true claims, and lower-confidence scoring may reduce revenue. Evaluation should measure these costs across domains and language varieties. The welfare bound also depends on calibration. Risk-based auditing could reduce audit costs, provided its probabilities are precommitted and independent of bids.

\paragraph{Empirical scope.}
The reported experiments use two lexical rankers, one open semantic ranker, a proxy for click quality, and construction-valid verification labels. The underlying placement comparisons reuse source conversations, so comparison-level bootstrap intervals do not establish uncertainty across independent conversations. They demonstrate the incentive problem under these conditions and test a controlled verification pipeline. They leave open performance on user clicks and naturally occurring claims. The full \textsc{CHO-Guard} study would require cross-encoders and listwise LLM rankers, verified product metadata, human claim labels, and preferably online or logged-auction data.

\paragraph{Further strategic behavior.}
The model considers a single slot and excludes advertiser collusion, falsified evidence, dynamic reputation, budget pacing, and strategic platform behavior. Multiple sponsored insertions would introduce click competition and potentially nonmonotonic service, as recent omission-based mechanisms emphasize \citep{arxiv261030999}.

\section{Conclusion}

Advertiser-authored context hints can affect relevance scores, eligibility, allocation, and price. Truthfulness in the monetary bid therefore leaves a separate incentive problem. Our analysis and pilot show how an advertiser can benefit by changing a hint while holding click quality fixed. \PCCA\ addresses this problem through evidence-linked claims, bid-independent processing, conservative scores, critical payments, and audits. Its bid guarantee is conditional on that processing; its semantic protection depends on verification quality and feasible penalties. The next empirical task is to measure those dependencies with realistic claims and competing advertisers.

\bibliographystyle{plainnat}
\bibliography{refs_arxiv,ref_bge,manual}

\appendix
\section{Reproducibility}

This source archive contains the manuscript, bibliography databases, compiled bibliography, and rendered figures. It does not include the experiment scripts, transformed data, instance-level outcomes, or cached model files needed to reproduce the reported numbers.

\section{Audit Design Notes}

Suppose routine verification rejects a false claim with probability $1-\eta$. Only the surviving fraction $\eta$ reaches the auction. Conditional on survival, the audit threshold in Theorem~3 is unchanged; unconditional expected gain is multiplied by $\eta$. If detection quality differs across claim families, deterrence requires $\alpha_k\delta_k\ge G_k/(G_k+F_k)$ for each family $k$, or a portfolio constraint when gains are nonseparable. Audit rates may depend on pre-bid claim features, but must remain independent of the scalar bid.

\end{document}